# Large and tunable intrinsic spin Hall conductivity in two-dimensional MXenes

Yuxuan Wang[1], Xuefei Li[1], Yanhui Chen[1], Xinxin Jiang[2], Bin Cui[3], Desheng Liu[3], Xi Zuo[1*], Meifeng Liu[1*]

[1]College of Physics and Electronic Science, Hubei Key Laboratory of Photoelectric Conversion Materials and Devices, Hubei Normal University, Huangshi 435002, China

[2]College of Physics and Electronic Engineering, Qilu Normal University, Jinan, 250200, Shandong, China

[3]School of Physics, National Demonstration Center for Experimental Physics Education, Shandong University, Jinan 250100, China

**E-mail address*: zuoxi@hbnu.edu.cn (Xi Zuo)

**E-mail address*: lmfeng1107@hbnu.edu.cn (Meifeng Liu)

## Abstract

Large and tunable intrinsic spin Hall responses in low-dimensional layered materials offer an attractive route to efficient spin-current generation and the development of next-generation spintronic devices. Here, using first-principles calculations and Wannier interpolation, we systematically investigate the intrinsic spin Hall conductivities (SHC) of 36 MXenes belonging to the $M_2X$, $M_3X_2$, and $M_4X_3$ families (M = Ta, Nb, V, Hf, Zr, Ti; X = C and N). The calculated SHC show strong variations with chemical composition and structural family, with 11 materials exhibiting magnitudes exceeding 200 $(\hbar/e)(\Omega\,\mathrm{cm})^{-1}$. Electronic structure and spin Berry curvature analyses reveal distinct microscopic origins of the SHC in representative $Ta_{n+1}X_n$ (X = C or N; n = 1-3): spin-orbit coupling opens gaps at Dirac-like crossings in $Ta_2X$, whereas multiband contributions from occupied valence states dominate in $Ta_3X_2$ and $Ta_4X_3$. Hubbard $U$ corrections induce substantial changes in the electronic band structures and SBC distributions, leading to enhanced SHC magnitude, while appropriate hole doping provides an additional approach of optimizing the SHC. We further demonstrate the tunability of SHC in $Ta_{n+1}C_n$ (n=1-3) through interlayer stacking and surface terminations (O, S, Se, and Te). Among the five bilayer stacking configurations considered, AB-stacked bilayers exhibit the largest SHC magnitude in all three systems, despite not being the energetically most stable configurations. Surface termination generally suppresses the SHC relative to pristine MXenes, but the extent of suppression depends strongly on the terminating species. Our findings establish MXenes as a promising family of materials for large intrinsic SHC and highlight the potential of electronic tuning, structural engineering, and surface functionalization for tailoring their spin Hall responses.

# 1. Introduction

The spin Hall effect (SHE), which enables the generation of transverse spin currents from longitudinal charge currents through spin-orbit coupling (SOC), has attracted considerable interest for its potential applications in spintronic devices [1]. Early investigations primarily focus on conventional heavy metals, such as Pt, Ta, and W, where strong SOC gives rise to substantial spin Hall conductivity (SHC) [2-4]. With advances in topological band theory, attention has increasingly turned to topological quantum materials, including topological insulators and topological semimetals [5, 6]. For the latter cases, the SOC-induced gaps near topological band crossings can generate pronounced spin Berry curvature (SBC), giving rise to substantial intrinsic spin Hall responses [7]. These advances have established a close link between electronic band topology and intrinsic spin Hall transport, providing valuable guidance for identifying and engineering candidate materials with large intrinsic SHE.

Beyond bulk materials, low-dimensional layered systems provide an additional platform for tailoring electronic structures and spin Hall responses [8, 9]. Among these materials, transition-metal dichalcogenides (TMDs) have attracted particular attention because of their diverse electronic structures and appreciable SOC. First-principles studies have revealed that monolayer transition-metal dichalcogenides ($MoS_2$, $MoSe_2$, $WS_2$, and $WSe_2$) exhibit intrinsic SHC approximately an order of magnitude larger than the bulk counterparts, owing to broken inversion symmetry and SOC [10]. Experimentally, Xu *et al.* report a high SHC ($0.1\text{-}1 \times 10^3\ (\hbar/e)(\Omega\ \mathrm{cm})^{-1}$) in large-area $PtTe_2$ thin films [11], while Song *et al.* demonstrate a large spin Hall angle of approximately 0.32 and a spin diffusion length of 2.2 μm in few-layer $MoTe_2$ at room temperature [12]. Theoretical investigations have further explored various approaches for controlling the intrinsic SHC, including stacking configurations in bilayer $PtTe_2$ [13], interlayer separation in bilayer $WTe_2$ [14], and Rashba SOC in monolayer Janus MoSSe [15]. Large and strain-tunable intrinsic SHCs have also been predicted in two-dimensional group-IV monochalcogenides [16]. More recently, Li *et al.* screen 4486 two-dimensional materials and identified several candidates with large intrinsic SHC, including $Te_4Os_3$, $Bi_4Pb_3$, and $Ge_3Bi_4$ [17]. Beyond the extensively studied TMDs, exploring new two-dimensional material families that combine large intrinsic SHC with diverse electronic, structural, and chemical degrees of freedom offers promising opportunities to broaden the range of candidate spin Hall materials and establish effective strategies for tuning their SHC.

MXenes, a family of two-dimensional transition-metal carbides and nitrides, have attracted considerable attention since their discovery through selective etching of layered MAX phases [18]. They exhibit rich structural diversity across the $M_2X$, $M_3X_2$, and $M_4X_3$ families, together with considerable compositional flexibility and tunable surface terminations, offering multiple degrees of freedom for tailoring their electronic structures and SHE [19]. For example, first-principles studies on pristine $Ta_{n+1}C_n$ (n= 1, 2, 3) reveal transition-metal *d*-derived electronic states near the Fermi level, featuring Dirac-like band crossings and pronounced SOC-induced band splitting [20]. Oxygen-functionalized $W_2CO_2$ is theoretically predicted to host a nontrivial topological insulating phase [21]. Bordoloi and Singh demonstrate sizable SHC in Janus $W_2COX$ (X =S, Se, Te), highlighting the role of nonlinear Rashba SOC in their spin Hall responses [22]. In our previous studies, we reveal nontrivial $Z_2$ topology and large intrinsic SHC in the parent MAX phases $M_{n+1}AlC_n$ (M=Nb, Ta; n=1, 2, 3) [23], as well as layer-dependent topological nodal features in few-layered $M_2C$ (M= V, Nb, Ta) [24]. These findings motivate extending the investigation of intrinsic SHC to a broader range of two-dimensional transition-metal carbides and nitrides. Nevertheless, the dependence of SHC on chemical composition, stacking configurations, and surface terminations remains to be systematically established.

Motivated by these findings, we systematically investigate the electronic structures and intrinsic SHC of 36 pristine monolayer MXenes belonging to the $M_2X$, $M_3X_2$, and $M_4X_3$ families (M = Ta, Nb, V, Hf, Zr, Ti; X=C, N), using first-principles calculations combined with Wannier interpolation. By analyzing their electronic structures and SBC distributions, we elucidate the mechanisms underlying the intrinsic SHC in representative Ta-based MXenes. We further investigate the effects of Hubbard $U$ corrections, carrier doping, bilayer stacking configurations, and surface terminations (O, S, Se, and Te) on the SHC. Our results provide a systematic understanding of intrinsic SHC across different MXene families and demonstrate various approaches for tuning their spin Hall properties.

## 2. Theory and computational details

First-principles calculations are carried out within density-functional theory (DFT) using Quantum ESPRESSO [25]. The exchange-correlation functional is described by the Perdew-Burke-Ernzerhof (PBE) generalized-gradient approximation [26] and projector augmented-wave (PAW) pseudopotentials [27]. The kinetic-energy cutoff for the wavefunctions and charge density is set to 90 and 1080 Ry, respectively. Electronic self-consistency calculations employ a 14×14×1 k-grid mesh. The convergence criterion for the electronic self-consistent calculations is set to $10^{-8}$ eV. All atomic positions are fully relaxed until the maximum residual forces on each atom are below 0.005 eV/Å. A vacuum thickness of at least 15 Å is introduced along the z direction to avoid interlayer interaction due to periodicity. The dynamical stability of the investigated structures is calculated using the PhononBench platform [28], which employs the MatterSim machine-learning interatomic potential with the finite-displacement method implemented in Phonopy [29]. Maximally localized Wannier functions (MLWFs) are constructed using Wannier90 to obtain the Wannier-interpolated band structures [30], which reproduce the DFT results well, as shown in Figs. S1-S2 of the Supplemental Material.

Based on the constructed MLWFs, the intrinsic SHC is calculated within the framework of linear response theory using the Kubo formula [31]:

$$\sigma_{ij}^{k} = -\frac{e^2}{\hbar}\frac{1}{VN_k}\sum_{n}\sum_{\boldsymbol{k}} f_{n\boldsymbol{k}}\Omega_{n,ij}^{k}(\boldsymbol{k}), \tag{1}$$

$$\Omega_{n,ij}^{k}(\boldsymbol{k}) = \hbar\sum_{m\neq n}\frac{-2Im\left[\langle n\boldsymbol{k}|\hat{j}_i^k|m\boldsymbol{k}\rangle\langle m\boldsymbol{k}|\hat{v}_j|n\boldsymbol{k}\rangle\right]}{(E_{nk}-E_{mk})^2}, \tag{2}$$

Here, $\hat{j}_i^k = \frac{1}{2}\{\hat{s}_k, \hat{v}_i\}$ is the spin current operator, with the spin operator $\hat{s}_k = \frac{\hbar}{2}\hat{\sigma}_k$, the velocity operator $\hat{v}_i = \frac{1}{\hbar}\frac{\partial H(\boldsymbol{k})}{\partial k_i}$, and $i, j, k = x, y, z$. $f_{n\boldsymbol{k}}$ is the Fermi-Dirac distribution for the $n$th band. $V$ is the primitive cell volume, and $N_k$ is the number of $k$ points used for sampling in the BZ. The unit of $\sigma_{ij}^{k}$ is $(\hbar/e)(\Omega\ \mathrm{cm})^{-1}$ and $\Omega_{n,ij}^{k}$ denotes the SBC, with units of $Å^2$. For the integral of the SHC, we perform k-mesh convergence tests and choose a 250 × 250 × 1 Wannier interpolation $k$ mesh with a 4 × 4 × 1 adaptive refinement $k$ mesh for the integral of the SHC. To account for the quasi-two-dimensional nature of the studied systems, the calculated SHC is rescaled using the effective layer thickness to eliminate its artificial dependence on the vacuum spacing [21]:

$$\sigma_{ij}^{\mathrm{k,eff}} = \frac{c}{t}\sigma_{ij}^{\mathrm{k,3D}},$$

Where $c$ is the lattice parameter including vacuum thickness, and $t$ is the effective thickness, which is measured as the vertical distance between the top atom and bottom X atom, with an additional 1 Å added to better represent the realistic monolayer thickness.

## 3. Results and discussion

### *3.1. Crystal structure and intrinsic SHE in monolayer MXenes*

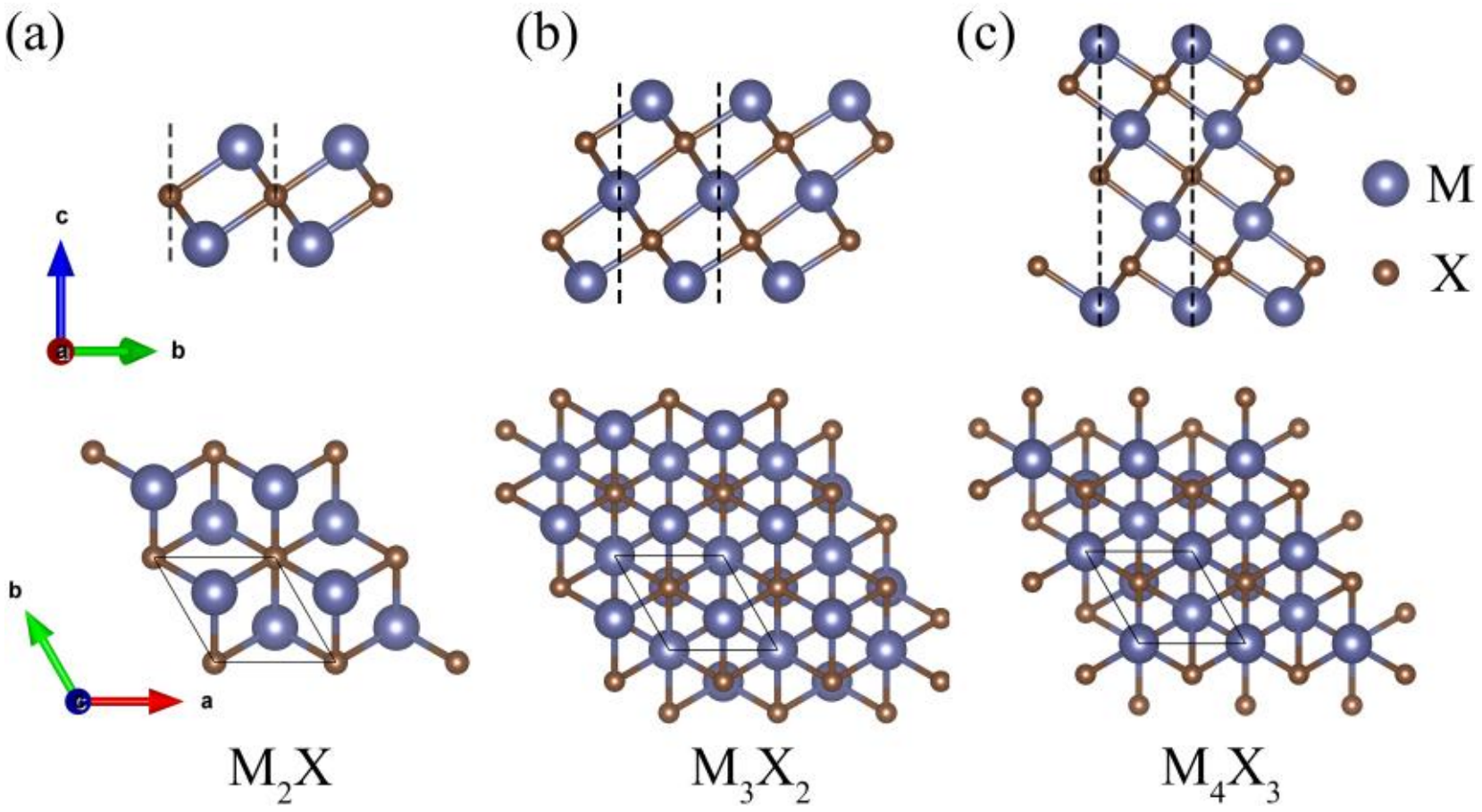

Fig. 1. Side (upper) and top views of monolayer MXenes: (a) $M_2X$, (b) $M_3X_2$, (c) $M_4X_3$ (M = Ta, Nb, V, Hf, Zr, Ti; X = C, N. The violet and brown spheres represent M and X atoms, respectively.

Fig. 1 illustrates the atomic structures of the pristine monolayer MXenes investigated in this work. These materials have the general formula $M_{n+1}X_n$ (n=1-3), where M = Ta, Nb, V, Hf, Zr, or Ti, and X = C or N. All structures crystallize in the trigonal space group $P\bar{3}m1$ (No. 164) and consist of alternating transition-metal and carbon /nitrogen atomic layers, forming three-, five-, and seven-layer structures for $M_2X$, $M_3X_2$, and $M_4X_3$ families, respectively. By considering six transition-metal elements, two X-site elements, and three structural families, we obtain a total of 36 MXenes to investigate the dependence of their electronic structures and intrinsic SHE on chemical composition and structural characteristics. As shown in Figs. S3-S4, the phonon spectra of all 36 monolayers exhibit no imaginary phonon frequencies, indicating their dynamical stability. The optimized lattice parameters are given in Table S1 and agree well with previous theoretical and experimental values.

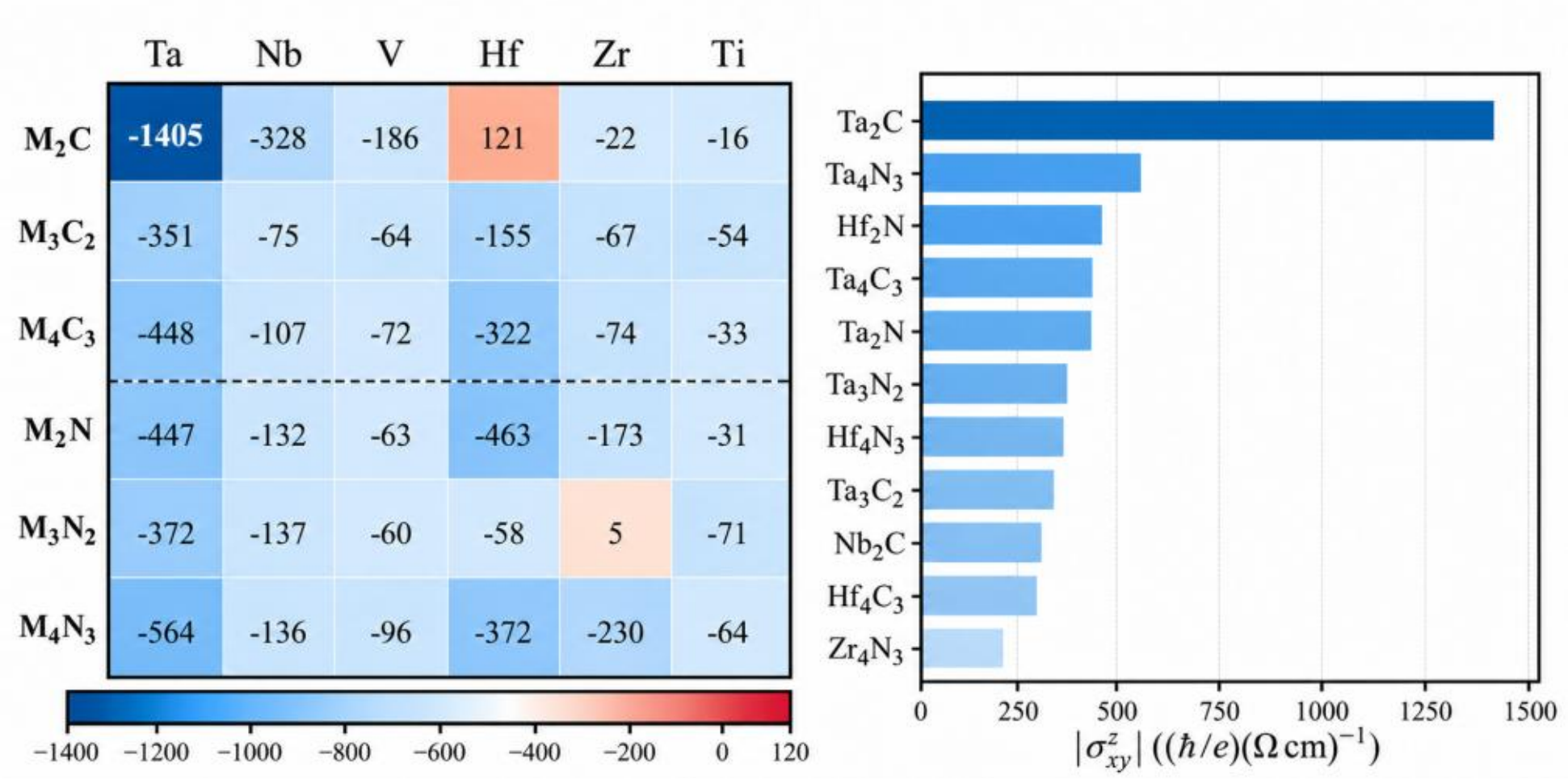

Fig. 2. Intrinsic SHC of monolayer $M_{n+1}X_n$ (M = Ta, Nb, V, Hf, Zr, Ti; X = C, N; n=1-3). The blue and brown spheres represent M and X atoms, respectively.

Fig. 2 summarizes the calculated SHC values at the Fermi level for the 36 monolayer MXenes $M_{n+1}X_n$ (M = Ta, Nb, V, Hf, Zr, Ti; X = C, N; n = 1-3). Among the investigated materials, 11 compounds exhibit SHC magnitudes exceeding 200 $(\hbar/e)(\Omega\,\mathrm{cm})^{-1}$, nine of which are Ta- and Hf-based, suggesting the important role of strong SOC in generating large intrinsic SHC. In particular, $Ta_2C$ exhibits the largest SHC magnitude of 1405 $(\hbar/e)(\Omega\,\mathrm{cm})^{-1}$ among all investigated compounds, more than twice the magnitude of any other compound. Notably, for a given M-X combination, the SHC varies nonmonotonically across the three structural families. For example, among Ta-based carbides, the SHC magnitude decreases markedly from $Ta_2C$ to $Ta_3C_2$ before increasing again in $Ta_4C_3$, whereas $Ta_4N_3$ exhibits the largest SHC among the corresponding Ta-based nitrides. The effect of C-to-N substitution also depends strongly on the structural family: it substantially suppresses the SHC magnitude in $Ta_2X$ but enhances it in $Ta_4X_3$. This effect is particularly pronounced in $Hf_2X$, where C-to-N substitution not only increases the SHC magnitude but also reverses its sign.

To elucidate the origin of the SHC differences among the $M_2X$, $M_3X_2$, and $M_4X_3$ MXenes, we examine the electronic band structures and SBC distributions of three Ta-based representatives, $Ta_2C$, $Ta_3C_2$, and $Ta_4C_3$, as shown in Fig. 3. For $Ta_2C$, SOC opens small hybridization gaps at two Dirac-like band crossings along K-Γ near the Fermi level, as highlighted by the ellipses in Fig. 3(a). These avoided crossings generate large SBC of opposite signs from the coupled bands, resulting in a substantial net contribution when the Fermi level lies within the gap. Another pronounced SBC contribution occurs along Γ-M, where two bands are separated by a small gap, as highlighted by the rectangle in Fig. 3(a). These band features are also evident in the two-dimensional SBC map of Fig. 3(d), where pronounced negative SBC is concentrated at the blue ring around Γ and teardrop-shaped hotspots. The SBC distributions along the high-symmetry paths, as presented in Fig. S5, further confirm that these regions provide the dominant contributions. Since the gapped band crossings are aligned around 0.2 eV below the Fermi level, a pronounced SHC peak appears in the energy-dependent SHC, as shown in the right panel of Fig. 3(a). For $Ta_3C_2$ and $Ta_4C_3$, SOC also opens small gaps at band crossings along K-Γ, as confirmed by comparison with the corresponding band structures without SOC in Figs. S6-S7. However, these gaps lie below the Fermi level, where both coupled bands are occupied and their SBC contributions largely compensate each other. Instead, the dominant SBC contributions arise from multiple valence bands along Γ-M and K-Γ, as highlighted by the rectangular boxes in Figs. 3(b) and 3(c). Unlike the Dirac-like anticrossings in $Ta_2C$, these regions involve several closely spaced bands without prominent SOC-induced gap opening. In $Ta_3C_2$, the main contributions arise from two valence bands approximately 1 eV below the Fermi level along Γ-M, together with another prominent contribution along K-Γ. On the other hand, $Ta_4C_3$ involves a larger number of contributing bands, including three valence bands around 1 eV below the Fermi level and another band closer to the Fermi level along Γ-M, as well as two valence bands along K-Γ. Accordingly, $Ta_4C_3$ displays six symmetry-related negative-SBC hotspots around Γ in Fig. 3(f), with stronger local contributions than $Ta_3C_2$ (see Fig. 3(e)). In addition to the Ta-based carbides discussed above, we also analyze the SBC distribution of the corresponding nitrides, $Ta_{n+1}N_n$ (n = 1-3), as presented in Fig. S8. The results reveal a similar trend: the SHC in $Ta_2N$ is primarily associated with SOC-gapped Dirac-like points, whereas that in $Ta_3N_2$ and $Ta_4N_3$ mainly arises from multiband SBC contributions involving occupied valence states below the Fermi level.

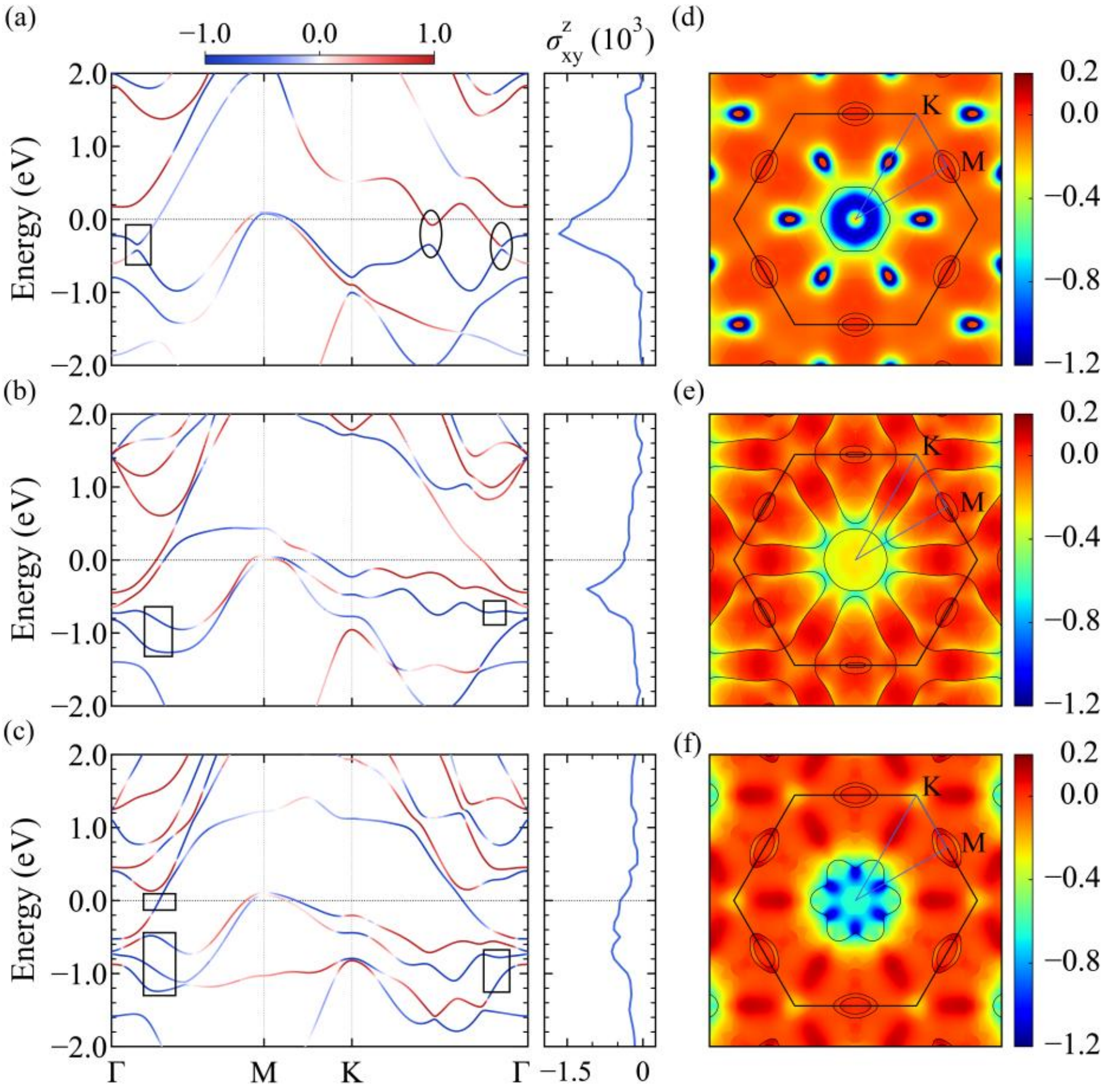

Fig. 3. Spin Berry curvature (SBC)-resolved band structures (left panels) and energy-dependent spin Hall conductivities (right panels) for $Ta_2C$ (a), $Ta_3C_2$ (b), and $Ta_4C_3$ (c). (d-f) Corresponding *k*-resolved SBC distributions in the two-dimensional Brillouin zone (BZ). The black circles in (a)-(c) highlight band regions associated with enhanced SBC. The black contours in (d)-(f) denote the Fermi surfaces, while the hexagons outline the first BZ. The Fermi level is set to zero.

## *3.2 Tuning the SHC by carrier doping and Hubbard-U corrections*

Since the energy-dependent SHC of MXenes can exhibit pronounced peaks away from the pristine Fermi level, we investigate the effect of hole doping on SHC within the rigid-band approximation. Table I summarizes the SHC at the pristine Fermi level and the maximum |SHC| achieved under hole doping for $Ta_{n+1}X_n$ (n=1-3; X= C or N), together with the corresponding chemical-potential shifts and hole concentrations. $Ta_2C$ exhibits the largest SHC magnitude, reaching 1657 $(\hbar/e)(\Omega\ \mathrm{cm})^{-1}$ at a chemical-potential shift of -0.2 eV, corresponding to a hole concentration of $4.0 \times 10^{14}\ e\ cm^{-2}$. Notably, $Ta_2N$ and $Ta_3C_2$ show pronounced enhancements, with their maximum |SHC| values increasing to 1422 and 1107 $(\hbar/e)(\Omega\ \mathrm{cm})^{-1}$ at chemical-potential shifts of -0.7 and -0.4 eV, respectively. By comparison, the maximum |SHC| are more modest for $Ta_4C_3$, $Ta_3N_2$, and $Ta_4N_3$, reaching 616, 602, and 853 $(\hbar/e)(\Omega\ \mathrm{cm})^{-1}$, respectively. These results demonstrate that hole doping provides an effective means of enhancing the intrinsic SHC across the investigated Ta-based MXenes, although the extent of enhancement depends strongly on the chemical composition and structural family.

Table I. Intrinsic SHC of six Ta-based MXenes at the pristine Fermi level and at the hole doping level that maximizes the SHC magnitude. Here, $\sigma_{xy}^{z}(0)$ denotes the SHC at the pristine Fermi level, while $\sigma_{xy}^{z}(\Delta\mu_h)$ denotes the SHC at the chemical-potential shift ($\Delta\mu_h$) corresponding to its maximum magnitude. $n_h$ denotes the corresponding two-dimensional hole concentration. The units of $\sigma_{xy}^{z}$, $\Delta\mu_h$, and $n_h$ are $(\hbar/e)(\Omega\ \mathrm{cm})^{-1}$, eV, and $10^{14}\ e\ \mathrm{cm}^{-2}$.

| Quantity | $Ta_2C$ | $Ta_3C_2$ | $Ta_4C_3$ | $Ta_2N$ | $Ta_3N_2$ | $Ta_4N_3$ |
| --- | --- | --- | --- | --- | --- | --- |
| $\sigma_{xy}^{z}(0)$ | -1405 | -351 | -448 | -447 | -372 | -564 |
| $\sigma_{xy}^{z}(\Delta\mu_h)$ | -1657 | -1107 | -616 | -1422 | -602 | -853 |
| $\Delta\mu_h$ | -0.2 | -0.4 | -0.7 | -0.7 | -1.4 | -0.3 |
| $n_h$ | 4.0 | 20.0 | 31.4 | 19.5 | 55.6 | 20.1 |

To investigate the effect of electronic correlations on the intrinsic SHC of Ta-based MXenes, we vary the on-site Hubbard parameter $U$ applied to the Ta 5*d* states from 0 to 3 eV in increments of 0.5 eV, as shown in Fig. 4(a) and 4(b). Although the SHC remains negative in all six MXenes, its magnitude exhibits markedly different dependence on Hubbard $U$ among different compounds. Among the Ta-based carbides, $Ta_2C$ exhibits the largest increase in |SHC|, from approximately 1405 to 1860 $(\hbar/e)(\Omega\,\mathrm{cm})^{-1}$ as $U$ increases from 0 to 3 eV. By comparison, $Ta_3C_2$ and $Ta_4C_3$ show a much weaker dependence on Hubbard $U$, with their |SHC| remaining below 600 $(\hbar/e)(\Omega\,\mathrm{cm})^{-1}$ throughout the investigated $U$ range. The Ta-based nitrides generally exhibit a stronger dependence on Hubbard $U$. In particular, the |SHC| values of $Ta_2N$ and $Ta_3N_2$ increase by approximately 39% and 102%, respectively, reaching about 620 and 750 $(\hbar/e)(\Omega\,\mathrm{cm})^{-1}$ at $U = 3\ \mathrm{eV}$. To further clarify the origin of the SHC enhancement in $Ta_2C$ and $Ta_3N_2$, we examine their electronic band structures and corresponding SBC distribution in the first BZ for different Hubbard $U$ values, as presented in Fig. S9-S14. As Hubbard $U$ increases, the enhanced on-site Coulomb repulsion enlarges the SOC-induced gaps at the Dirac-like crossings, accompanied by an expanded region of pronounced negative SBC in momentum space. The resulting increase in net negative SBC integrated over the Brillouin zone accounts for the enhanced SHC magnitude.

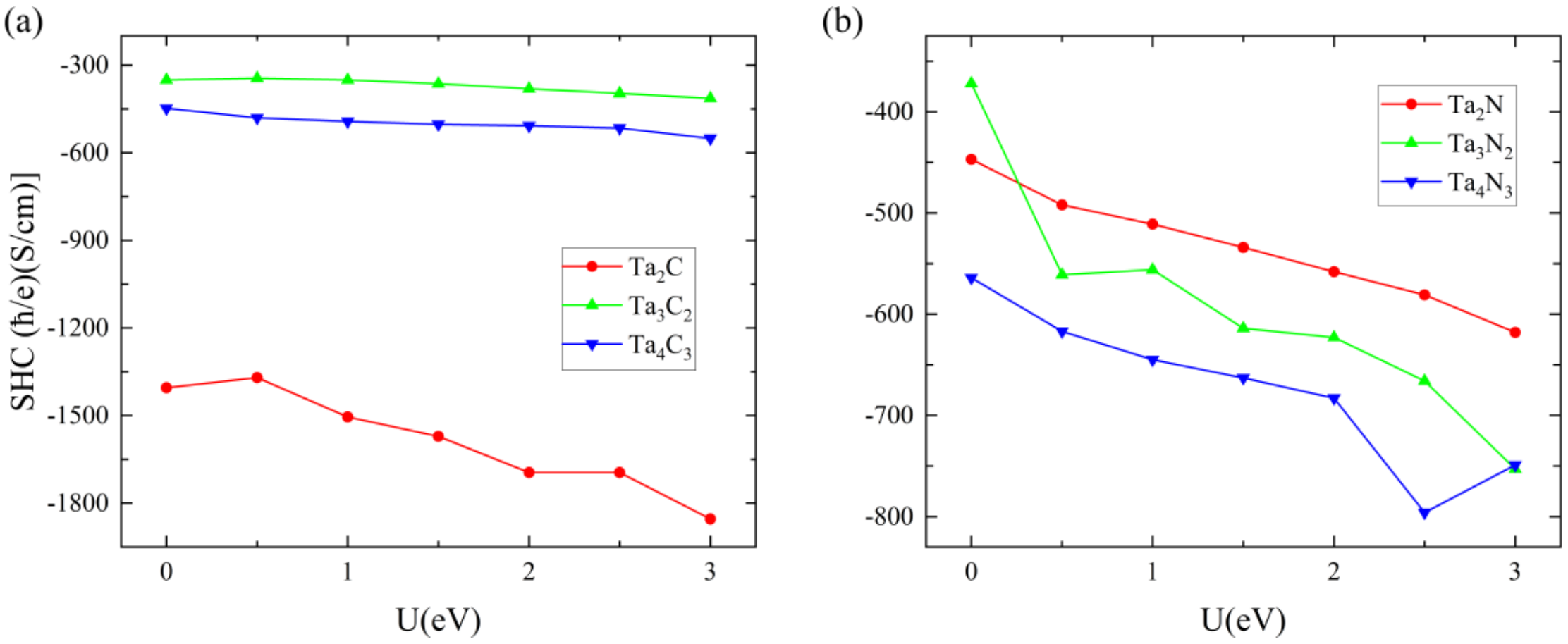

Fig. 4 Intrinsic SHC of Ta-based carbides (a) and nitrides (b) versus Hubbard $U$.

### *3.3. Effects of interlayer stacking and surface termination on SHC*

To investigate the effect of interlayer stacking on the intrinsic SHC, we consider five stacking configurations (AA-AE) for bilayer $Ta_2C$, $Ta_3C_2$, and $Ta_4C_3$, with their atomic arrangements illustrated in Fig. S15. Table II summarizes the relative total energies of these configurations, showing that AA stacking is energetically favored for $Ta_2C$, whereas AC stacking is preferred for both $Ta_3C_2$ and $Ta_4C_3$. Fig. 5 compares the SHC values across the different stacking configurations. For $Ta_2C$, the |SHC| values are nearly identical for AA and AB stacking. By contrast, a more pronounced stacking dependence is observed in $Ta_3C_2$ and $Ta_4C_3$. For $Ta_3C_2$, the |SHC| increases from approximately 398 $(\hbar/e)(\Omega\,\mathrm{cm})^{-1}$ in AC stacking to 527 $(\hbar/e)(\Omega\,\mathrm{cm})^{-1}$ in AB stacking. Notably, AB stacking exhibits the largest |SHC| in all three bilayer systems, although it is higher in energy than the corresponding lowest-energy configuration. The corresponding stacking-dependent SBC distributions are further analyzed in Fig. S16-S18. These results demonstrate that the energetically preferred stacking arrangement does not necessarily maximize the SHC, highlighting interlayer stacking as an effective structural degree of freedom for tuning the intrinsic SHE in MXenes.

Table II. Relative total energies (in eV per unit cell) of five stacking configurations (AA-AE) for bilayer $Ta_2C$, $Ta_3C_2$, and $Ta_4C_3$. Energies are referenced to the lowest-energy configuration of each compound.

| | AA | AB | AC | AD | AE |
| --- | --- | --- | --- | --- | --- |
| $Ta_2C$ | 0.000 | 0.406 | 1.533 | 0.572 | 0.802 |
| $Ta_3C_2$ | 0.562 | 1.628 | 0.000 | 0.732 | 0.853 |
| $Ta_4C_3$ | 1.535 | 0.237 | 0.000 | 0.526 | 0.194 |

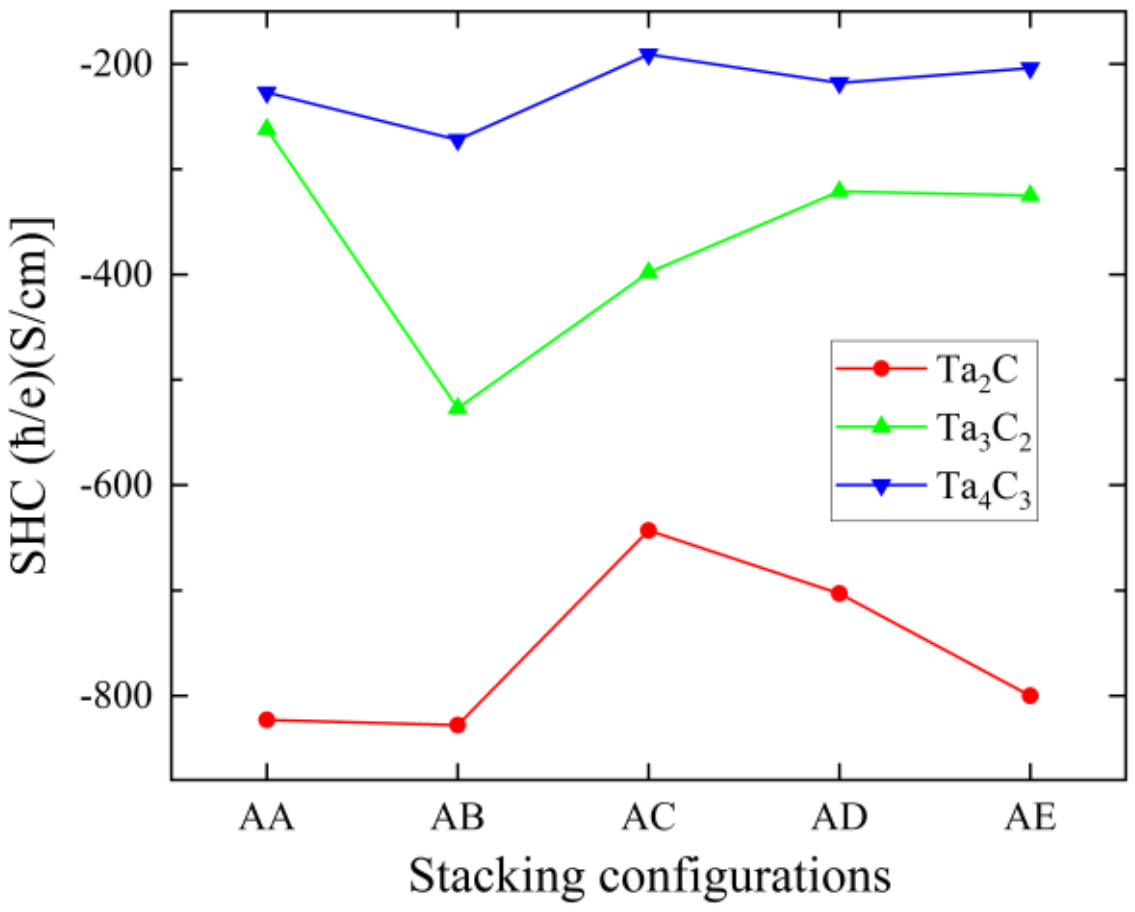

Fig. 5. Intrinsic spin Hall conductivities of bilayer $Ta_2C$, $Ta_3C_2$, and $Ta_4C_3$ for five stacking configurations (AA-AE).

Finally, we investigate the effect of surface termination on the intrinsic SHC of $Ta_2C$, $Ta_3C_2$, and $Ta_4C_3$, considering four termination species (O, S, Se, and Te) at three possible adsorption sites (A, B, and T), as illustrated in Fig. 6. For each termination species, we optimize all possible termination configurations and compare their relative total energies (see Figs. S19-S21). The lowest-energy configuration for each system is then selected for the subsequent SHC calculations, with the corresponding results in Table III. Firstly, it is found that $Ta_3C_2$ adopts the AA configuration for all termination species, whereas the preferred termination configurations in $Ta_2C$ and $Ta_4C_3$ depend on the specific terminating species. Secondly, surface termination suppresses the |SHC| in all investigated systems compared with the pristine MXenes, although the extent of suppression depends strongly on the terminating species and structural families. Te-terminated $Ta_2C$ and $Ta_3C_2$ retain sizable |SHC| values of 441 and 203 $(\hbar/e)(\Omega\ \mathrm{cm})^{-1}$, respectively. In contrast, O termination nearly quenches the SHC in $Ta_2C$, whereas Se termination in $Ta_3C_2$ not only strongly suppresses its magnitude but also reverses the sign of the SHC. A different trend is observed in $Ta_4C_3$, where S termination retains the largest |SHC| among the four terminations, reaching 233 $(\hbar/e)(\Omega\ \mathrm{cm})^{-1}$. The origins of these termination-dependent SHC are further elucidated by analyzing the electronic band structures and SBC distributions in Figs. S22-S24. These results highlight surface functionalization as an effective route for tuning the intrinsic SHC in MXenes.

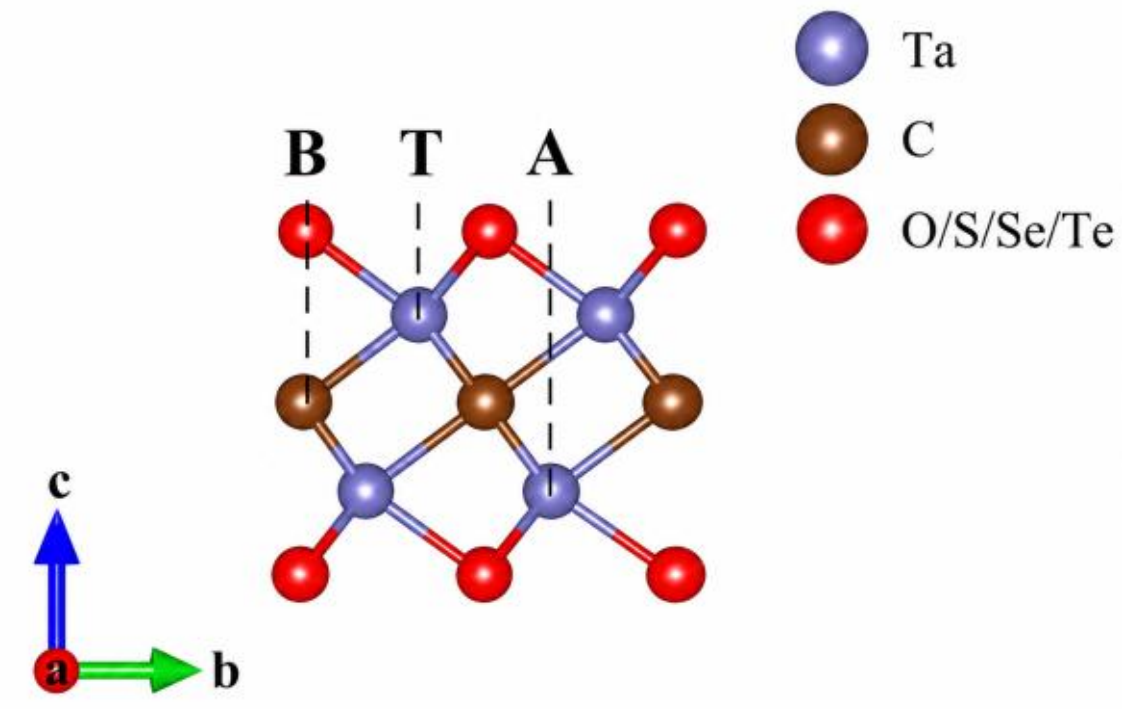

Fig. 6. Schematic side view of the possible adsorption sites for surface terminations in $Ta_{n+1}C_n$ MXenes, illustrated using $Ta_2C$ as an example. T denotes the top site directly above a surface Ta atom, while A and B denote hollow sites above underlying Ta and C atoms. Respectively. The violet, brown, and red spheres represent Ta, C, and termination atoms (O, S, Se, or Te), respectively.

Table III. Lowest-energy termination configurations and corresponding intrinsic SHC of O-, S-, Se-, and Te-terminated $Ta_2C$, $Ta_3C_2$, and $Ta_4C_3$. SHC values are given in units of $(\hbar/e)(\Omega\ \mathrm{cm})^{-1}$.

| Materials | Termination configuration | SHC |
| --- | --- | --- |
| $Ta_2CO_2$ | AA | -7 |
| $Ta_2CS_2$ | AB | -64 |
| $Ta_2CSe_2$ | AB | -70 |
| $Ta_2CTe_2$ | AA | -441 |
| $Ta_3C_2O_2$ | AA | -85 |
| $Ta_3C_2S_2$ | AA | -116 |
| $Ta_3C_2Se_2$ | AA | 14 |
| $Ta_3C_2Te_2$ | AA | -203 |
| $Ta_4C_3O_2$ | AA | -82 |
| $Ta_4C_3S_2$ | BB | -233 |
| $Ta_4C_3Se_2$ | BB | -163 |
| $Ta_4C_3Te_2$ | BB | -77 |

## 4. Conclusion

In summary, we have systematically investigated the intrinsic SHC of 36 monolayer MXenes spanning different transition-metal species, X-site elements, and structural families. Among these compounds, 11 materials exhibit large SHC, with Ta- and Hf-based MXenes accounting for the majority of these candidates. In particular, $Ta_2C$ exhibits the largest SHC, reaching ~1400 $(\hbar/e)(\Omega\ \mathrm{cm})^{-1}$. Electronic structure and spin Berry curvature analyses reveal distinct mechanisms underlying the SHC across the different MXene families. Specifically, the large SHC in $M_2X$ is primarily associated with SOC-gapped Dirac-like crossings near the Fermi level, whereas that in $Ta_3C_2$ and $Ta_4C_3$ is dominated by multiband contributions from occupied valence states below the Fermi level.

We further demonstrate that the intrinsic SHC can be tuned by electronic, structural, and chemical approaches. Hubbard $U$ corrections induce changes in the electronic structure and SBC distribution, accompanied by enhanced $|SHC|$, particularly in Ta-based nitrides. Hole doping provides an additional means of optimizing the SHC through changes in the chemical potential. Beyond these electronic effects, interlayer stacking introduces an additional structural degree of freedom for controlling the SHC, with the energetically most stable configuration not necessarily exhibiting the largest response. Surface termination generally suppresses the SHC, while some terminated systems retain sizable values, particularly $Ta_2CTe_2$, $Ta_3C_2Te_2$, and $Ta_4C_3S_2$. Overall, our findings establish MXenes as a promising family of two-dimensional materials for large and tunable intrinsic SHE, and provide guidance for tailoring the SHC through electronic, structural, and chemical degrees of freedom.

## CRediT authorship contribution statement

Yuxuan Wang: Data curation, Formal analysis, Writing – original draft, Xuefei Li: Data curation, Formal analysis, Yanhui Chen: Investigation, Data curation, Xinxin Jiang: Investigation, Bin Cui: Methodology, Writing – review & editing, Desheng Liu: Writing – review & editing, Xi Zuo: Investigation, Supervision, Writing – review & editing, Conceptualization, Funding acquisition. Meifeng Liu: Supervision, Writing – review & editing.

## Declaration of competing interests

The authors declare that they have no known competing financial interests or personal relationships that could have appeared to influence the work reported in this paper.

## Acknowledgements

This work is supported by National Natural Science Foundation of China (Grant Nos. 12304139) and Natural Science Foundation of Shandong Province (Grant No. ZR2024QA191).

## Appendix A. Supplementary data

Supplementary data to this article can be found online at ××××××××

## Data availability

Data will be made available on request.

## References

[1] T. Jungwirth, J. Wunderlich, K. Olejník, Spin Hall effect devices, Nat. Mater. 11 (2012) 382–390. https://doi.org/10.1038/nmat3279

[2] M.-H. Nguyen, D.C. Ralph, R.A. Buhrman, Spin torque study of the spin Hall conductivity and spin diffusion length in platinum thin films with varying resistivity, Phys. Rev. Lett. 116 (2016) 126601. https://doi.org/10.1103/PhysRevLett.116.126601

[3] L. Liu, C.-F. Pai, Y. Li, H.W. Tseng, D.C. Ralph, R.A. Buhrman, Spin-torque switching with the giant spin Hall effect of tantalum, Science 336 (2012) 555–558. https://doi.org/10.1126/science.1218197

[4] T. Tanaka, H. Kontani, M. Naito, T. Naito, D.S. Hirashima, K. Yamada, J. Inoue, Intrinsic spin Hall effect and orbital Hall effect in 4d and 5d transition metals, Phys. Rev. B 77 (2008) 165117. https://doi.org/10.1103/PhysRevB.77.165117

[5] N.H.D. Khang, Y. Ueda, P.N. Hai, A conductive topological insulator with large spin Hall effect for ultralow power spin–orbit torque switching, Nat. Mater. 17 (2018) 808–813. https://doi.org/10.1038/s41563-018-0137-y

[6] Y. Sun, Y. Zhang, C. Felser, B. Yan, Strong intrinsic spin Hall effect in the TaAs family of Weyl semimetals, Phys. Rev. Lett. 117 (2016) 146403. https://doi.org/10.1103/PhysRevLett.117.146403

[7] E. Derunova, Y. Sun, C. Felser, S.S.P. Parkin, B. Yan, Giant intrinsic spin Hall effect in $W_3Ta$ and other A15 superconductors, Sci. Adv. 5 (2019) eaav8575. https://doi.org/10.1126/sciadv.aav8575

[8] H. Kurebayashi, J.H. Garcia, S. Khan, J. Sinova, S. Roche, Magnetism, symmetry and spin transport in van der Waals layered systems, Nat. Rev. Phys. 4 (2022) 150–166. https://doi.org/10.1038/s42254-021-00403-5

[9] F. Wang, G. Shi, K.-W. Kim, H.-J. Park, J.G. Jang, H.R. Tan, M. Lin, Y. Liu, T. Kim, D. Yang, S. Zhao, K. Lee, S. Yang, A. Soumyanarayanan, K.-J. Lee, H. Yang, Field-free switching of perpendicular magnetization by two-dimensional $PtTe_2/WTe_2$ van der Waals heterostructures with high spin Hall conductivity, Nat. Mater. 23 (2024) 768–774. https://doi.org/10.1038/s41563-023-01774-z

[10] W. Feng, Y. Yao, W. Zhu, J. Zhou, W. Yao, D. Xiao, Intrinsic spin Hall effect in monolayers of group-VI dichalcogenides: a first-principles study, Phys. Rev. B 86 (2012) 165108. https://doi.org/10.1103/PhysRevB.86.165108

[11] H. Xu, J. Wei, H. Zhou, J. Feng, T. Xu, H. Du, C. He, Y. Huang, J. Zhang, Y. Liu, H. Wu, C.

Guo, X. Wang, Y. Guang, H. Wei, Y. Peng, W. Jiang, G. Yu, X. Han, High spin Hall conductivity in large-area type-II Dirac semimetal $PtTe_2$, Adv. Mater. 32 (2020) 2000513. https://doi.org/10.1002/adma.202000513

[12] P. Song, C.-H. Hsu, G. Vignale, M. Zhao, J. Liu, Y. Deng, W. Fu, Y. Liu, Y. Zhang, H. Lin, V.M. Pereira, K.P. Loh, Coexistence of large conventional and planar spin Hall effect with long spin diffusion length in a low-symmetry semimetal at room temperature, Nat. Mater. 19 (2020) 292–298. https://doi.org/10.1038/s41563-019-0600-4

[13] J. Li, H. Jin, Y. Wei, H. Guo, Tunable intrinsic spin Hall conductivity in bilayer $PtTe_2$ by controlling the stacking mode, Phys. Rev. B 103 (2021) 125403. https://doi.org/10.1103/PhysRevB.103.125403

[14] P. Zhang, S. Hu, H. Gao, W. Yao, J. Li, Y. Wang, M. Li, W. Ren, Tunable intrinsic spin Hall conductivity in two-dimensional van der Waals ferroelectric $WTe_2$, ACS Appl. Electron. Mater. 6 (2024) 7791–7798. https://doi.org/10.1021/acsaelm.4c01060

[15] S.-B. Yu, M. Zhou, D. Zhang, K. Chang, Spin Hall effect in the monolayer Janus compound MoSSe enhanced by Rashba spin–orbit coupling, Phys. Rev. B 104 (2021) 075435. https://doi.org/10.1103/PhysRevB.104.075435

[16] J. Sławińska, F.T. Cerasoli, H. Wang, S. Postorino, A. Supka, S. Curtarolo, M. Fornari, M. Buongiorno Nardelli, Giant spin Hall effect in two-dimensional monochalcogenides, 2D Mater. 6 (2019) 025012. https://doi.org/10.1088/2053-1583/ab0146

[17] F. Li, X. Liu, V. Chaudhary, R. Xie, C. Shen, H. Wang, H. Zhang, High-throughput screening of spin Hall conductivity in two-dimensional materials, Nano Lett. 26 (2026) 2289–2296. https://doi.org/10.1021/acs.nanolett.5c06229

[18] A. VahidMohammadi, J. Rosen, Y. Gogotsi, The world of two-dimensional carbides and nitrides (MXenes), Science 372 (2021) eabf1581. https://doi.org/10.1126/science.abf1581

[19] A. Thakur, J. Kim, B.C. Wyatt, Y. Gogotsi, B. Anasori, Composition–structure–property relationships in MXenes, Nat. Rev. Mater. 11 (2026) 516–531. https://doi.org/10.1038/s41578-026-00911-9

[20] N.J. Lane, M.W. Barsoum, J.M. Rondinelli, Correlation effects and spin-orbit interactions in two-dimensional hexagonal 5d transition metal carbides, $Ta_{n+1}C_n$ (n = 1, 2, 3), EPL 101 (2013) 57004. https://doi.org/10.1209/0295-5075/101/57004

[21] H. Weng, A. Ranjbar, Y. Liang, Z. Song, M. Khazaei, S. Yunoki, M. Arai, Y. Kawazoe, Z. Fang, X. Dai, Large-gap two-dimensional topological insulator in oxygen functionalized MXene, Phys. Rev. B 92 (2015) 075436. https://doi.org/10.1103/PhysRevB.92.075436

[22] A. Bordoloi, S. Singh, Exploring nonlinear Rashba effect and spin Hall conductivity in Janus MXenes $W_2COX$ (X = S, Se, Te), Phys. Rev. B 110 (2024) 245421. https://doi.org/10.1103/PhysRevB.110.245421

[23] Y. Chen, H.-Y. Lu, W. Yang, M. Liu, B. Cui, D. Liu, B. Huang, X. Zuo, Giant spin Hall effects and topological surface states in the ternary-layered MAX carbides $M_{n+1}AlC_n$ (M = Nb, Ta; n = 1, 2, 3), Phys. Rev. B 113 (2026) 125146. https://doi.org/10.1103/j5dm-1wn2

[24] X. Zuo, Y. Feng, N. Liu, B. Huang, M. Liu, D. Liu, B. Cui, Layer number dependent spin Hall effects in transition metal monocarbides $M_2C$ (M = V, Nb, Ta), Phys. Rev. B 108 (2023) 195129. https://doi.org/10.1103/PhysRevB.108.195129

[25] P. Giannozzi, S. Baroni, N. Bonini, M. Calandra, R. Car, C. Cavazzoni, D. Ceresoli, G.L. Chiarotti, M. Cococcioni, I. Dabo, A. Dal Corso, S. De Gironcoli, S. Fabris, G. Fratesi, R. Gebauer,

U. Gerstmann, C. Gougoussis, A. Kokalj, M. Lazzeri, L. Martin-Samos, N. Marzari, F. Mauri, R. Mazzarello, S. Paolini, A. Pasquarello, L. Paulatto, C. Sbraccia, S. Scandolo, G. Sclauzero, A.P. Seitsonen, A. Smogunov, P. Umari, R.M. Wentzcovitch, QUANTUM ESPRESSO: a modular and open-source software project for quantum simulations of materials, J. Phys.: Condens. Matter 21 (2009) 395502. https://doi.org/10.1088/0953-8984/21/39/395502

[26] J.P. Perdew, K. Burke, M. Ernzerhof, Generalized gradient approximation made simple, Phys. Rev. Lett. 77 (1996) 3865–3868. https://doi.org/10.1103/PhysRevLett.77.3865

[27] P.E. Blöchl, Projector augmented-wave method, Phys. Rev. B 50 (1994) 17953–17979. https://doi.org/10.1103/PhysRevB.50.17953

[28] X.-Q. Han, Z.-F. Gao, W.-K. Li, P.-J. Guo, Z.-Y. Lu, PhononBench: a large-scale phonon-based benchmark for dynamical stability in crystal generation, AI Sci. 2 (2026) 035005. https://doi.org/10.1088/3050-287X/ae9ee4

[29] A. Togo, L. Chaput, T. Tadano, I. Tanaka, Implementation strategies in phonopy and phono3py, J. Phys.: Condens. Matter 35 (2023) 353001. https://doi.org/10.1088/1361-648X/acd831

[30] G. Pizzi, V. Vitale, R. Arita, S. Blügel, F. Freimuth, G. Géranton, M. Gibertini, D. Gresch, C. Johnson, T. Koretsune, J. Ibañez-Azpiroz, H. Lee, J.-M. Lihm, D. Marchand, A. Marrazzo, Y. Mokrousov, J.I. Mustafa, Y. Nohara, Y. Nomura, L. Paulatto, S. Poncé, T. Ponweiser, J. Qiao, F. Thöle, S.S. Tsirkin, M. Wierzbowska, N. Marzari, D. Vanderbilt, I. Souza, A.A. Mostofi, J.R. Yates, Wannier90 as a community code: new features and applications, J. Phys.: Condens. Matter 32 (2020) 165902. https://doi.org/10.1088/1361-648X/ab51ff

[31] J. Qiao, J. Zhou, Z. Yuan, W. Zhao, Calculation of intrinsic spin Hall conductivity by Wannier interpolation, Phys. Rev. B 98 (2018) 214402. https://doi.org/10.1103/PhysRevB.98.214402